\documentclass{article}
\usepackage{microtype}

\usepackage[letterpaper,margin=1in]{geometry} 
\usepackage[numbers,sort&compress]{natbib} 

\usepackage[table]{xcolor}
\usepackage{amsmath}
\usepackage{amssymb}
\usepackage{mathrsfs}
\usepackage{amsthm}
\usepackage{enumitem}
\usepackage{graphicx}
\graphicspath{{./}{./figures/}{./figs/}{../}{../figures/}{../figs/}{../../}{../../figures/}{../../figs/}}
\usepackage[small]{caption}
\usepackage{hyperref}
\usepackage{doi}
\usepackage{thm-restate}
\usepackage{mathtools}
\usepackage{xspace}
\usepackage[capitalize, nameinlink]{cleveref}
\usepackage{orcidlink}
\usepackage{algorithm}
\usepackage[noend]{algpseudocode}

\newcommand{\LOCAL}{\textsf{LOCAL}\xspace}

\newcommand{\ID}{\operatorname{ID}}
\newcommand{\poly}{\operatorname{poly}}
\newcommand{\dist}{\operatorname{dist}}
\newcommand{\cbm}{covering $b$-matching\xspace}

\newcommand{\cthree}{covering $3$-matching\xspace}

\newcommand{\extract}{\textsc{ExtractHall}}

\Crefname{remark}{Remark}{Remarks}
\Crefname{observation}{Observation}{Observations}
\Crefname{claim}{Claim}{Claims}
\Crefname{oq}{Question}{Questions}

\theoremstyle{plain}
\newtheorem{theorem}{Theorem}[section]
\newtheorem{lemma}[theorem]{Lemma}

\newtheorem{observation}[theorem]{Observation}

\theoremstyle{definition}
\newtheorem{definition}[theorem]{Definition}

\theoremstyle{plain}

\theoremstyle{remark}

\title{Logarithmic-Time Deterministic Distributed Maximum Matching Approximation}
\author{Yann Bourreau \and Sebastian Brandt}
\date{}

\begin{document}

\maketitle

\begin{abstract}
We present a simple deterministic algorithm that computes a constant-factor approximation of a maximum-cardinality matching in $O(\log n)$ rounds in the LOCAL model of distributed computing.
Our result improves on the previous published (resp.\ unpublished) deterministic state of the art of $\widetilde O(\log^{4/3}n)$ rounds (resp.\ $O(\log^{1.2}n)$ rounds) by Ghaffari and Grunau [STOC'23], and makes constant-approximate maximum matching one of the first major optimization problems for which deterministic logarithmic complexity has been achieved.
\end{abstract}

\section{Introduction}

In this work, we present a simple deterministic algorithm that computes a constant-factor approximation of a maximum matching in $O(\log n)$ rounds on $n$-node graphs in the \LOCAL{} model of distributed computation.
Before describing our results in detail and putting them into context, we introduce the model of computation.

\paragraph{The LOCAL model.}
We work in the standard \LOCAL{} model of distributed computing~\cite{linial1987distributive}.
In this model, the (finite simple undirected) input graph $G = (V,E)$ is considered as a communication network where each vertex (or node) represents a computational entity and each edge represents a communication link between its endpoints.
Each vertex is assigned a globally unique $O(\log n)$-bit string, called its \emph{identifier} or \emph{ID}.
Initially, every vertex knows the number $n = |V|$ of vertices of the input graph, its own identifier, and, if a problem with input beyond the graph topology is considered, its local input.
For example, in the weighted matching problem, the local input of a vertex includes the weights of its incident edges.
We remark that, for our algorithms, it suffices if the vertices know a polynomial upper bound on $n$ instead of its exact value.

Computation proceeds in synchronous rounds.
In each round, each vertex sends an arbitrarily large message to each neighbor and, after receiving the messages its neighbors sent in the same round, performs an unrestricted amount of local computation.
At the end of the computation, each vertex outputs its local part of the global solution; for a matching, the endpoints of every edge must agree on whether that edge belongs to the matching.
Each vertex can decide individually when it terminates; the running time is the number of rounds until all vertices have terminated.
Thus, the model measures how far information must travel through the network, without restricting message size or local computation.

All algorithms presented in this paper are deterministic.
When discussing previous work, we explicitly indicate which results use randomization.
In the randomized \LOCAL{} model, the only difference is that instead of receiving an identifier, each vertex has access to a private random bit string of unlimited length.
Unless indicated otherwise, cited randomized results hold with high probability, i.e., with success probability at least $1 - 1/n$.
Throughout our work, we will use $\Delta$ to denote the maximum degree of the input graph.

\paragraph{The pursuit of logarithmic-time algorithms.}
Since the beginnings of research in the \LOCAL{} model roughly four decades ago, one of its main objectives has been to obtain faster algorithms for graph problems central to the model.
These include the four fundamental symmetry-breaking problems: maximal independent set (MIS), maximal matching, $(\Delta+1)$-vertex coloring, and $(2\Delta-1)$-edge coloring.
Other important locally checkable problems\footnote{A problem is locally checkable if it can be described by a list of local conditions such that a proposed solution is valid if and only if it satisfies the listed conditions in the constant-radius neighborhood of every vertex. For example, standard proper vertex coloring problems are locally checkable as they can be described via the local condition that the endpoints of every edge have different colors (that come from a prescribed color space).}
include finding an assignment that avoids all bad events in an instance of the Lov\'asz local lemma (LLL), computing vertex colorings with at most $\Delta$ colors, and computing edge colorings with at most $2\Delta-2$ colors.
A second major direction is the approximation of optimization problems, such as maximum matching, minimum vertex cover, minimum dominating set, maximum independent set, and MaxCut.
Here, the aim is to obtain a solution whose size or weight is close to the optimum, even though vertices may have access only to a small neighborhood.

For several of these optimization problems, lower bounds show that a good approximation requires information from a substantial part of the input graph: Kuhn, Moscibroda, and Wattenhofer~\cite{kuhn2016local} prove that constant-factor approximation of maximum matching, minimum vertex cover, and minimum dominating set requires $\Omega(\sqrt{\log n/\log \log n})$ rounds, even for randomized algorithms.
For several locally checkable problems, the known deterministic lower bounds are closer to logarithmic in $n$, e.g., MIS and maximal matching require $\Omega(\log n/\log\log n)$ rounds~\cite{balliu2021lower}, while the LLL (even for very restrictive LLL criteria), $\Delta$-vertex coloring, and $(2\Delta-2)$-edge coloring require $\Omega(\log n)$ rounds, already on constant-degree graphs~\cite{BrandtEtAl16,ChangKP16,ChangHLPU20}.
Khoury and Schild~\cite{KhourySchild26} recently even proved an almost-logarithmic \emph{randomized} lower bound for one of the four fundamental symmetry-breaking problems: they showed that MIS requires $\Omega(\log n/\log\log n)$ rounds, even when only a fixed positive success probability is required.
For the time being, this lower bound is not known to apply to maximal matching or maximum matching approximation.

On the upper-bound side, randomized $O(\log n)$-round algorithms have long been known for the four symmetry-breaking problems~\cite{Luby1986}.
For maximum matching, randomization also allows a $(1+\varepsilon)$-approximation in $O(\log n)$ rounds for every fixed $\varepsilon>0$~\cite{LotkerPP15}.
Logarithmic-time randomized approximation schemes are known more generally for a broad class of packing problems (and up to $\poly(\log \log n)$-factors in the runtime also for covering problems) \cite{ChangLi23}.
In recent years, \emph{deterministic} algorithms have made substantial progress through network decomposition and methods for rounding fractional solutions~\cite{RozhonGhaffari20,GG23,GG2024}.
These approaches give polylogarithmic round complexity; in particular, for the four symmetry-breaking problems they provide the current published state of the art of $\widetilde O(\log^{5/3} n)$ rounds.\footnote{We use $\widetilde O(\cdot)$ to hide a factor polylogarithmic in the argument.}
We note that, in unpublished independent work, Ghaffari and Grunau obtain an upper bound of $\widetilde O(\log^{1.6} n)$ rounds for one of the four problems, namely, maximal matching~\cite{GGbreak26}.
In the same work, Ghaffari and Grunau also provide an improvement over the published state of the art of $\widetilde O(\log^{4/3} n)$ rounds \cite{GG23} for deterministic constant-approximate (and $(1 + \varepsilon)$-approximate) maximum matching, achieving a runtime of $\widetilde O(\log^{1.2} n)$ rounds.

While logarithmic-time (or even slightly faster) deterministic algorithms (that hold on general graphs) have been obtained for some problems\footnote{Most notably, a sinkless orientation can be computed in $O(\log n)$ rounds on graphs of minimum degree at least three~\cite{GhaffariSu17} and a $(2+\varepsilon)$-approximation, resp.\ $2$-approximation, of minimum-weight vertex cover can be computed in $O(\log\Delta/(\varepsilon\log\log\Delta))$ rounds~\cite{BarYehudaCS17}, resp.\ $O(\log n)$ rounds~\cite{BenBasatEKS23}. Obtaining a $(1+\varepsilon)$-approximation for vertex cover in deterministic logarithmic time remains elusive, even in the unweighted case.}, no such algorithms are known for any of the four fundamental symmetry-breaking problems (or the other discussed locally checkable problems) or approximation versions thereof, such as computing a constant-approximate maximum matching. 
Obtaining logarithmic-time deterministic algorithms for such central problems remains a major goal of distributed computing.

\subsection{Our Contributions}

\paragraph{Constant-factor approximation in logarithmic time.}
We present a deterministic $O(\log n)$-round algorithm for constant-factor maximum matching approximation.
To state our result formally, let us write $\nu(G)$ for the maximum possible size of a matching, i.e., of a set of edges no two of which share an endpoint, in $G$.
An $\alpha$-approximation is a matching of size at least $\nu(G)/\alpha$.
We prove the following.

\begin{restatable}{theorem}{MaximumMatching}\label{thm:maximum-matching}
There exists a deterministic \LOCAL{} algorithm that computes a matching $M$ with $|M|\geq\nu(G)/12$ in $O(\log n)$ rounds.
\end{restatable}

Our result improves on the best previously published deterministic bound for constant-approximate maximum matching, standing at $\widetilde O(\log^{4/3}n)$ rounds, due to Ghaffari and Grunau~\cite{GG23} (and on the unpublished $\widetilde O(\log^{1.2}n)$-round bound from~\cite{GGbreak26}).
Up to a $\poly(\log \log n)$-factor, Theorem~\ref{thm:maximum-matching} also brings the state of the art for \emph{deterministic} algorithms down to the best currently known \emph{randomized} complexity, which is achieved by the recent work of Davies-Peck~\cite{Davies-Peck26} who obtains a constant approximation to maximum matching in $O(\log n/\log^2\log n)$ rounds.\footnote{We remark that the result of~\cite{Davies-Peck26} succeeds with probability at least $1-\exp(-\Omega((\log n)^{1-\delta}))$ for any fixed $\delta\in(0,1)$, which is a slightly weaker guarantee than the customary high-probability guarantee.}

\paragraph{Simplicity.}
In the era of proof abundance that mathematics and theoretical computer science are currently arguably entering (see, e.g., \cite{Tao26}), in our opinion obtaining the \emph{simplest possible} algorithms achieving state-of-the-art (or even tight) runtimes is of utmost importance.
While we would certainly welcome further simplifications, we believe that our approach for proving Theorem~\ref{thm:maximum-matching} makes substantial progress towards this objective and is hopefully quite close to the conceptually simplest possible way of obtaining an $O(\log n)$-round complexity for constant-approximate maximum matching.
We hope this simplicity will enable researchers to make use of our ideas and results to make further progress, e.g., for the closely related maximal matching problem.

We note that, while there is still a gap to the known lower bounds, it is plausible that the logarithmic upper bounds our algorithms achieve might be tight or tight up to a $\poly(\log \log n)$-factor (which emphasizes the importance of focusing on simplicity).
We will discuss possible optimality after outlining our approach in Section~\ref{sec:our-approach}.

\subsection{Our Approach}\label{sec:our-approach}

\paragraph{A conceptually simple combinatorial algorithm.}
We start the overview of our high-level approach by giving a bird's eye view of the algorithm we use to obtain Theorem~\ref{thm:maximum-matching}.
At the heart of our approach lies the computation of an edge set in which every vertex is incident to at most a constant number of selected edges, and every edge of the original graph shares an endpoint with at least one selected edge.
We call such a set a \emph{covering $b$-matching}, where $b$ bounds the number of selected edges incident to a vertex.
We show how to compute a covering $b$-matching for some constant $b$ in a logarithmic number of rounds; once this edge set has been found, computing a maximal matching within it gives a constant-factor approximation of a maximum matching of the original graph.

We note that our simple outline constitutes a new avenue of approaching maximum matching approximation in the LOCAL model; in particular, comparing our approach to the previous state-of-the-art algorithm by Ghaffari and Grunau~\cite{GG23}, we neither require the computation of fractional matchings nor make use of involved clustering and rounding procedures.
Next, we discuss the outlined steps in more detail.

\paragraph{Sufficiency of computing a covering $b$-matching.}
Let us start by explaining the intermediate problem we use more precisely.
For an integer $b\geq 1$, a covering $b$-matching is an edge set $F\subseteq E$ with two properties.
First, every vertex is incident to at most $b$ edges of $F$.
Second, every edge of $G$ has at least one endpoint that is incident to an edge of $F$.
Equivalently, the graph $(V,F)$ has maximum degree at most $b$, and the vertices incident to $F$ form a vertex cover of $G$.
When $b=1$, these conditions say exactly that $F$ is a maximal matching.
For larger $b$, they permit a vertex to have several incident selected edges, while still forbidding an (unselected) edge between two vertices that have no selected edge.
We note that our covering $b$-matching problem is equivalent to what is called a ``$0$-maximal $b$-matching'' by Brandt and Olivetti in~\cite{BrandtOlivetti20}, who consider variants of matching problems with two parameters.
Note further that the notion of a covering $b$-matching is weaker than the notion of a maximal $b$-matching, where every unselected edge must have an endpoint incident to $b$ selected edges.

Next we discuss how the computation of a covering $b$-matching helps for obtaining a constant-approximate maximum matching.
Let $C$ denote the vertices incident to some fixed covering $b$-matching $F$ of $G$.
Every edge of a maximum matching has at least one endpoint that is contained in $C$, and for any two distinct edges in the maximum matching their endpoints contained in $C$ are distinct, so $\nu(G)\leq |C|$.
Now compute a maximal matching $Q$ in the subgraph $(V,F)$ of $G$.
In $(V,F)$, every vertex in $C$ is an endpoint of an edge of $Q$ or a neighbor of such an endpoint.
Moreover, as $(V,F)$ has maximum degree at most $b$, for each edge $uv\in Q$, there are at most $2b$ vertices that are identical to or a neighbor of $u$ or $v$ in $(V,F)$.
It follows that $|C|\leq 2b|Q|$, and hence $|Q|\geq\nu(G)/(2b)$.

As a maximal matching can be computed in $O(\log^* n)$ rounds on constant-degree graphs~\cite{PanconesiRizzi01}, a constant-approximate maximum matching $Q$ can be computed in $O(\log^* n)$ rounds if a covering $b$-matching is initially provided and $b$ is constant.
Therefore, all we need to do to obtain an $O(\log n)$-round algorithm for constant-approximate maximum matching is to compute a covering $b$-matching in $O(\log n)$ rounds for some constant $b$.

\paragraph{Computing a covering $b$-matching.}
To obtain such a covering $O(1)$-matching in logarithmic time, we first show how to obtain a covering $b$-matching for $b = 3$ \emph{on bipartite graphs}.

\begin{restatable}{theorem}{CoveringThree}\label{thm:intro-covering}
There exists a deterministic \LOCAL{} algorithm that, on every bipartite graph whose bipartition is known to the vertices, computes a covering $3$-matching in $O(\log n)$ rounds.
\end{restatable}

To lift this result to general graphs, we start by applying the algorithm achieving Theorem~\ref{thm:intro-covering} to the \emph{bipartite double cover} of the input graph $G$.
In the bipartite double cover, the vertex set consists of two copies of each vertex $v$ of $G$ (which we call the left and right copy of $v$), and for each edge $uv$ of $G$ there are two copies in the bipartite double cover: one between the left copy of $u$ and the right copy of $v$, and the other between the left copy of $v$ and the right copy of $u$.
After computing a covering $3$-matching on the bipartite double cover of $G$ using Theorem~\ref{thm:intro-covering}, we select an edge of $G$ if and only if at least one of its two copies is in the computed covering $3$-matching.
This selection mechanism guarantees that the selected edges form a covering $6$-matching of $G$ (which gives rise to the factor $12$ in Theorem~\ref{thm:maximum-matching} by setting $b = 6$ in the inequality $|Q|\geq\nu(G)/(2b)$ discussed above).
Note that an algorithm executed on the (virtual) bipartite double cover of $G$ can be simulated on the actual input graph $G$ without any overhead in the runtime, by letting each vertex simulate its two copies.

Hence, all that is left to do to obtain the desired logarithmic-time constant-approximate maximum matching algorithm is to prove Theorem~\ref{thm:intro-covering}.
To this end, we will make use of the approach of Brandt, Maus, Narayanan, Schager, and Uitto who show how to compute a matching in a bipartite graph that saturates one of the two sides~\cite{BMNSU_halls_thm_soda25}.
More specifically, they prove that, on any bipartite graph in which the minimum degree $\delta$ on the ``left'' side of the bipartition is strictly larger than the maximum degree $\rho$ on the ``right'' side of the bipartition, a matching that matches every vertex on the left side can be computed in $O(\log_{\delta/\rho}n)$ rounds.

Inspired by this idea, we prove a similar result that holds for every bipartite graph.
Since it applies to all bipartite graphs, our result is necessarily weaker than the saturating version of \cite{BMNSU_halls_thm_soda25}.
The proof of \cite{BMNSU_halls_thm_soda25} relies on the fact that the $O(\log n)$-hop neighborhood of every node of $G$ contains a Hall subgraph, and shows that such subgraphs can be repeatedly found and removed from $G$.
For general bipartite graphs, a Hall subgraph need not exist, so we relax this notion to capacity-$2$ Hall subgraphs.
A capacity-$2$ Hall subgraph consists of two vertex sets $D$ and $S$ such that every vertex of $S$ can be assigned to one of its neighbors in $D$, with every vertex of $D$ receiving at most two vertices of $S$.
We show that such structures can also be repeatedly extracted from the graph.

The distributed algorithm of \cite{BMNSU_halls_thm_soda25} works as follows.
Every node computes a Hall subgraph that contains it, and then propagates this subgraph.
Every node then picks its assignment based on the message it received from the node with the highest identifier among those whose Hall subgraph contains it.
This algorithm is correct because of the structure of Hall subgraphs and the highest-identifier rule.
Our algorithm follows the same procedure, and it is correct for similar reasons, thanks to the structure of capacity-$2$ Hall subgraphs.

To our knowledge, all prior applications of the distributed Hall approach of~\cite{BMNSU_halls_thm_soda25} are for locally checkable problems; our work is the first to use this powerful framework to improve the state of the art for a major global optimization problem.
We hope that our approach will lead to further approximation results obtained by making use of this framework.

\paragraph{How close are our runtimes to optimal?}
For constant-factor maximum matching approximation, the best currently known lower bound is $\Omega(\sqrt{\log n/\log\log n})$, due to the work of Kuhn, Moscibroda, and Wattenhofer~\cite{kuhn2016local}.
While this leaves a polynomial gap to our $O(\log n)$-round upper bound, there are nevertheless concrete reasons to ask whether our running time might be optimal (possibly up to factors polynomial in $\log\log n$).
First, even with randomization, the best currently known constant-factor algorithm is faster by only an $(\log^2\log n)$-factor and still in the $\widetilde O(\log n)$-regime~\cite{Davies-Peck26}.
Second, the corresponding locally checkable problem of maximal matching has a known lower bound of $\Omega(\log n/\log\log n)$~\cite{balliu2021lower}.
Third, as shown very recently by Khoury and Schild~\cite{KhourySchild26}, for the related MIS problem, neither the $\Omega(\sqrt{\log n/\log\log n})$-round lower bound mentioned above~\cite{kuhn2016local} (that also applies to MIS), nor its recent slight improvement to $\Omega(\sqrt{\log n})$ in~\cite{KhourySchild25} is close to tight, even in the randomized case: in fact, randomized MIS must have a complexity between $\Omega(\log n/\log \log n)$ and $O(\log n)$.
These comparisons do not prove a stronger lower bound for constant-approximate maximum matching, but they provide evidence that a tight runtime of $\widetilde \Theta(\log n)$ is a highly plausible possibility.

We note that for our intermediate problem a stronger conclusion holds true: since covering $3$-matching is exactly the $0$-maximal $3$-matching problem from~\cite{BrandtOlivetti20}, the lower bounds proved in that work imply a deterministic $\Omega(\log n/\log\log n)$-round lower bound for covering $3$-matching, even on bipartite graphs with a known bipartition.
Thus, Theorem~\ref{thm:intro-covering} is optimal up to a $(\log\log n)$-factor.
A substantially faster algorithm for matching approximation would have to avoid solving this intermediate problem on every input.

\subsection{Related Work}

\paragraph{Maximal and approximate matchings.}
It is well-known that every maximal matching is a $2$-approximation of a maximum-cardinality matching. 
Thus computing maximal matchings would be a natural starting point for computing a distributed approximation of a maximum matching. 
A lot of research has been done, trying to obtain faster algorithms for computing maximal matching.
Luby's randomized MIS algorithm~\cite{Luby1986}, applied to the line graph, gives an $O(\log n)$-round maximal matching algorithm. 
Until recently, this was the best known algorithm to compute a $(2+\varepsilon)$-approximation of a maximum matching.
In the deterministic setting, Ha\'n\'ckowiak, Karo\'nski, and Panconesi~\cite{hanckowiak2001distributed} established that maximal matching can be computed in polylogarithmic time.
Subsequent bounds include $O(\log^2\Delta\cdot\log n)$ rounds using Fischer's method~\cite{Fischer17} and $\widetilde O(\log^{5/3}n)$ rounds using the MIS algorithm of Ghaffari and Grunau~\cite{GG2024}.
The lower bound of Balliu, Brandt, Hirvonen, Olivetti, Rabie, and Suomela~\cite{balliu2021lower} shows that deterministic maximal matching requires almost logarithmic time in the worst case.
For randomized maximal matching, Khoury and Schild~\cite{KhourySchild25} prove an $\Omega(\min\{\log\Delta,\sqrt{\log n}\})$ lower bound, even on trees.

\paragraph{Deterministic matching approximation through rounding and clustering.}
The most common way of obtaining directly a matching approximation has been to use the technique of fractional matchings. 
A fractional matching assigns a nonnegative value to every edge so that the sum of the values on edges incident to each vertex is at most one.
In $O(\log\Delta)$ rounds, one can compute a fractional matching whose total value is within a constant factor of the maximum matching size~\cite{Fischer17}.
Then \cite{Fischer17}, manages to to convert these fractional edge values into a set of disjoint edges without losing too much of the total value.
This gives a $(2+\varepsilon)$-approximation of maximum-cardinality matching in $O(\log^2\Delta\cdot\log(1/\varepsilon)+\log^*n)$ rounds.
Ghaffari and Grunau~\cite{GG23} improve the dependence on $n$ by combining rounding with a carefully chosen clustering of the graph and obtain a $\widetilde O(\log^{4/3}n)$ rounds algorithm.

\paragraph{Improving the approximation ratio}
Another part of the research has focused on improving the approximation ratio, mainly obtaining a $(1+\varepsilon)$-approximation.
Lotker, Patt-Shamir, and Pettie~\cite{LotkerPP15} obtain a randomized $(1+\varepsilon)$-approximation in $O(\log n)$ rounds for every fixed $\varepsilon>0$.
Ghaffari and Portmann~\cite{GhaffariPortmann22} show how to use a constant-factor matching algorithm as a subroutine in a particularly simple algorithm for near-optimal matching.
On bipartite graphs, their reduction is deterministic and makes a number of calls to the constant-factor algorithm that is polynomial in $1/\varepsilon$ while on general graphs the number of calls is exponential in $1/\varepsilon$ and the algorithm is randomized.
Fischer, Mitrovi\'c, and Uitto~\cite{FischerMU22} give a deterministic reduction that works directly on general graphs with polynomial dependence on $1/\varepsilon$.

\paragraph{Faster randomized approximation.}
Bar-Yehuda, Censor-Hillel, Ghaffari, and Schwartzman~\cite{BarYehudaCGS17} obtain a $(1+\varepsilon)$-approximation of cardinality matching and a $(2+\varepsilon)$-approximation of weighted matching in $O(\log\Delta/\log\log\Delta)$ rounds for fixed $\varepsilon$, with the approximation guarantees in expectation.
The dependence on $\Delta$ matches the corresponding term in the lower bound of Kuhn, Moscibroda, and Wattenhofer~\cite{kuhn2016local}.
Davies-Peck~\cite{Davies-Peck26} improves the dependence on $n$ for $(2+\varepsilon)$-approximate cardinality matching to $O(\log n/(\log\log n)^2)$.

\paragraph{Distributed Hall's theorem and matching relaxations.}
The main technique in our approximation result is based on a distributed version of Hall's theorem.
Hall's theorem~\cite{Hall1935OnRO} characterizes when a bipartite graph has a matching covering every vertex on a specified side.
Brandt, Maus, Narayanan, Schager, and Uitto~\cite{BMNSU_halls_thm_soda25} use this characterization to identify small-diameter subgraphs that can be solved independently and whose solutions can be combined, and obtain several results including a fast $3\Delta/2$-edge coloring algorithm.
Bourreau, Brandt, and Narayanan~\cite{BourreauBN26} extend the distributed Hall method and use it to compute a $(\Delta+1)$-edge coloring of bipartite graphs deterministically in $O(g(\Delta)\log n)$ rounds.

\subsection{Roadmap}
Section~2 introduces the notation and the results from the literature that we use.
Section~3 gives an informal overview of the construction.
Section~4 proves Theorem~\ref{thm:intro-covering}, and Section~5 derives the constant-factor approximation for unweighted matching on general graphs.

\section{Preliminaries and Notation}
\label{sec:prelim}

\paragraph{Graphs.}
We consider finite simple undirected graphs $G=(V,E)$ with $n=|V|\geq 2$, and all logarithms are to base two.
For a vertex $v$, we denote by $N_G(v)$ its set of neighbors, and for $A\subseteq V$, we write $N_G(A)=\bigcup_{v\in A}N_G(v)$.
We write $G[A]$ for the subgraph induced by $A$, and $G-A$ for $G[V\setminus A]$.
For a vertex $r$ and an integer $t\geq 0$, the radius-$t$ ball around $r$ is $B_G(r,t)=\{v\in V:\dist_G(r,v)\leq t\}$.
For an edge set $F\subseteq E$, we denote by $\deg_F(v)$ the number of edges of $F$ incident to $v$.
A bipartite graph with sides $X$ and $Y$ is written $G=(X,Y,E)$; when $G$ is an input graph, every vertex knows its side.

\paragraph{Matchings.}
A matching is an edge set in which no two edges share an endpoint.
A matching is \emph{maximal} if no edge can be added to it, and \emph{maximum} if it has the largest possible cardinality.
We denote by $\nu(G)$ the size of a maximum matching of $G$, and for $\alpha\geq 1$, an $\alpha$-approximation of a maximum matching is a matching $M$ with $|M|\geq\nu(G)/\alpha$.
A matching \emph{saturates} a vertex set if every vertex of the set is incident to a matching edge.

\begin{definition}[Covering $b$-matching]
\label{def:covering}
Let $G=(V,E)$ be a graph and $b\geq 1$ an integer.
A \emph{\cbm} of $G$ is an edge set $M\subseteq E$ satisfying
\[
    \deg_M(v)\leq b \quad\text{for every }v\in V,
    \qquad\text{and}\qquad
    \deg_M(u)+\deg_M(v)\geq 1 \quad\text{for every }uv\in E.
\]
\end{definition}

In other words, $M$ has maximum degree at most $b$ and the vertices incident to $M$ form a vertex cover of $G$.
A covering $1$-matching is a maximal matching.

\paragraph{Structural results.}

Hall's theorem~\cite{Hall1935OnRO} states that a bipartite graph $H=(A,B,E_H)$ admits a matching saturating $A$ if and only if $|N_H(T)|\geq|T|$ for every $T\subseteq A$.
We use the following capacitated variant.

\begin{definition}[Capacity-2 Hall graph]
\label{def:cap2hall}
A bipartite graph $H=(D,S,E_H)$ is a \emph{capacity-2 Hall graph with respect to $S$} if
\[
    |T|\leq 2|N_H(T)| \qquad\text{for every }T\subseteq S.
\]
We call $D$ the \emph{doubled side} and $S$ the \emph{single side} of $H$.
A \emph{capacity-2 assignment} of $S$ to $D$ is an edge set $F\subseteq E_H$ with $\deg_F(s)=1$ for every $s\in S$ and $\deg_F(d)\leq 2$ for every $d\in D$.
\end{definition}

\begin{lemma}
\label{lem:cap2hall}
A bipartite graph $H=(D,S,E_H)$ is a capacity-2 Hall graph with respect to $S$ if and only if it admits a capacity-2 assignment of $S$ to $D$.
\end{lemma}

\begin{proof}
Replace every vertex of $D$ by two copies with the same neighborhood.
Capacity-2 assignments of $S$ to $D$ correspond exactly to matchings saturating $S$ in the resulting graph, and the Hall condition for $S$ in the resulting graph is exactly the condition of \Cref{def:cap2hall}.
\end{proof}

The structures we extract are capacity-2 Hall graphs that, in addition, contain the full neighborhood of their doubled side.

\begin{definition}[Closed Hall structure]
\label{def:closed}
Let $R$ be a bipartite graph.
A \emph{closed Hall structure} in $R$ is a triple $(D,S,F)$ such that $D\neq\varnothing$ is contained in one side of $R$, $S=N_R(D)$, and $F$ is a capacity-2 assignment of $S$ to $D$ in $R[D\cup S]$.
\end{definition}


\paragraph{Algorithmic subroutines.}
We use the following classic result for computing maximal matchings in bounded-degree graphs.

\begin{lemma}[\cite{linial1987distributive}]
\label{lem:bounded-degree-mm}
There is a deterministic \LOCAL algorithm that computes a maximal matching of any $n$-vertex graph of maximum degree $\Delta$ in $O(\Delta+\log^* n)$ rounds.
\end{lemma}

\section{Technical Overview}
\label{sec:overview}

In this section, we explain the main ideas behind \Cref{thm:intro-covering} and how it implies \Cref{thm:maximum-matching}.
We first consider bipartite graphs with a known bipartition, and then describe the reduction from general graphs.

\paragraph{A new way to obtain an approximation by computing a relaxation of maximal matching.}
It is common knowledge that every maximal matching yields a $2$-approximation to a maximum matching.
This follows from the fact that every maximal matching $M$ is maximal in the sense that every edge $e$ has one of its endpoints covered by $M$.
Thus, for every edge $e^*=(u,v)$ in a maximum matching $M^*$, there is at most one edge in $M$ covering $v$ and at most one covering $u$.
By maximality, every edge of \(M^*\) meets an edge of \(M\). Since \(M^*\) is a matching, each edge of \(M\) meets at most two edges of \(M^*\). Hence \(|M^*|\leq 2|M|\).
Our starting point is the observation that we can obtain a similar property and a constant-factor approximation if we allow every vertex to be covered by a constant number of selected edges.
Indeed, given a \cbm $M$ for a constant $b$, that is, a cover of the nodes such that every node is covered by at most $b$ edges, the vertices incident to $M$ form a vertex cover of size at least $\nu(G)$.
A maximal matching of the bounded-degree graph formed by $M$ can be computed in $O(\log^* n)$ rounds and covers a constant fraction of this vertex cover, thus yielding a constant-factor approximation of a maximum matching.
Our central task is therefore to compute a \cbm for some constant $b$ in $O(\log n)$ rounds.

\paragraph{Technique overview}
Our technique is similar to a lot of other $O(\log n)$ rounds algorithm in the \LOCAL model. Every node independently finds a structure in its $O(\log n)$ neighborhood. Then, each node informs every other node in its neighborhood about this structure. Every node then performs some local action depending on the message it received. The structures found by the nodes need some requirement in order to satisfy the property we want in the end. 

\paragraph{Finding capacity-2 Hall subgraphs}
Before presenting the distributed algorithm, we show some structural property which is satisfied in the $O(\log n)$ around each node in the graph. Let $r$ be a node of the graph which has collected its entire $O(\log n)$-hop neighborhood.
In that neighborhood, we show that it can find what we call a capacity-2 Hall subgraph $E_H$, $(D,S,E_H)$, where $D$ is a set of nodes given capacity $2$ and $S$ is a set of nodes given capacity $1$.
One crucial equality satisfied in that subgraph is $S=N(D)$, which means literally that every neighbor of a node in $D$ is contained in $S$.
This equality will be essential for the next step.
Another crucial property is that every node in $S$ is matched to a node in $D$.

Such a subgraph can be found in the $O(\log n)$-hop around $r$.
First, there must exist a set $A$ in the $O(\log n)$-hop around $r$ $r$ such that $|N_R(A)|<2|A|$.
The inequality $|N_R(A)|<2|A|$ alone does not give the capacity-2 Hall condition, since some subset of $N_R(A)$ may have too few neighbors in $A$.
However, we show in \Cref{lem:capacity-2-hall-extraction} that some nonempty subset $D\subseteq A$ satisfies the capacity-2 Hall condition.
To obtain this, we simply remove the neighborhoods of sets violating the Hall condition repeatedly until we obtain a capacity-2 Hall subgraph.

\paragraph{Obtaining an assignment for each root.}
The capacity-2 Hall subgraph may not contain $r$ itself. One particularity is that every capacity-2 Hall subgraphs is what we call a closed Hall structure, as there exist a triple $(D,S,F)$, with $D$ and $S$ the set of vertices of the subgraph and $F$ a saturating matching between $D$ and $S$.
However, we want $r$ to be contained in such a structure, so that every node of the graph finds a structure in which it is contained.
Therefore, we do not stop after finding one capacity $2$ Hall subgraph, but continue finding such subgraphs until we find one that contains $r$.
We do this by storing the assignment of the subgraph, deleting its vertices in the local simulation, and repeating the search from $r$ in the residual graph until an extracted structure contains $r$.
This does not require any additional communication, as everything is done locally by $r$ and depends only on $r$.
Hence, every extracted doubled vertex lies at distance at most $O(\log n)$ from $r$.

Let $D_r$, $S_r$, and $F_r$ be the unions of the doubled sides, single sides, and assignments stored by $r$ for every closed Hall structure that was extracted. We show that $(D_r,S_r,F_r)$ is also a closed hall structure.
Since the extracted subgraphs are vertex-disjoint, $F_r$ still gives exactly one edge to every vertex of $S_r$ and at most two to every vertex of $D_r$.
The less immediate property is that $S_r$ contains the \emph{full} neighborhood of $D_r$ in the original graph.
This follows from the fact that when a doubled vertex is removed, all of its remaining neighbors are removed with it, so doubled vertices from different extractions cannot be adjacent.
Every neighbor of a doubled vertex must therefore belong to the single side of the same or an earlier extraction.
As we show in \Cref{lem:unionhallgraph}, this gives
\[
    r\in D_r\cup S_r
    \qquad\text{and}\qquad
    N_G(D_r)=S_r.
\]
Overall, the local computation provides an assigned edge either to the root itself or to all of its neighbors.

\paragraph{Combining overlapping assignments.}
Now that we have found this specific closed Hall structure for every node in the graph, we focus on the distributed part of our algorithm.
The properties of the structure extracted by every node allow us to control the overlap between the assignments of different nodes.
The algorithm works as follows.
After computing its structure, every node $r$ proposes to every $u\in S_r$ its unique incident edge in $F_r$.
Then, after receiving all proposals, each vertex in the graph selects the proposal from the node with the largest identifier.
The output consists of all selected edges, where an edge is included as soon as one of its endpoints selects it.

This selection of edges already gives a proper cover of the graph.
Indeed, a vertex that belongs to some computed set $S_r$ receives a proposal and selects an edge.
A vertex $v$ that belongs to no such set must lie at least in $D_v$, thanks to its own closed Hall structure $(S_v,D_v,F_v)$.
Since $N_G(D_v)=S_v$, all its neighbors receive at least one proposal, namely the one from the structure of $v$, and select one edge.

The key point is that the same rule also bounds the degrees: a node $v$ can be selected by its neighbors at most twice.
Consider a vertex $v$ that receives an edge selected by one of its neighbors, and let $r_*$ be the highest-priority root with $v\in D_{r_*}$.
Every neighbor of $v$ belongs to $S_{r_*}$ and therefore receives a proposal from $r_*$.
Now suppose that a neighbor $u$ selects an edge toward $v$ proposed by root $r$.
Then $v\in D_r$, so $r$ has priority at most that of $r_*$.
However, $u$ received a proposal from $r_*$ and selected one with the highest priority, which forces $r=r_*$.
Thus, all edges selected toward $v$ come from the same assignment $F_{r_*}$, which contributes at most two of them.
Together with the edge that $v$ may select itself, this gives a degree of at most three.

\paragraph{From bipartite graphs to general graphs.}
For a general input graph, we run the bipartite algorithm on its bipartite double cover and project the selected edges back onto the original graph.
Since each vertex has two copies, each incident to at most three selected edges, the projected edge set $F$ has maximum degree at most six, and its endpoints form a vertex cover $C$ of the original graph.
A maximal matching $Q$ of $F$ can be computed in $O(\log^* n)$ rounds, and every vertex of $C$ is an endpoint of $Q$ or adjacent in $F$ to an endpoint of $Q$.
Each edge of $Q$ thus accounts for at most twelve vertices of $C$, which gives $\nu(G)\leq|C|\leq 12|Q|$.

\section{Covering 3-matchings in bipartite graphs}
\label{sec:covering}

In this section, we prove \Cref{thm:intro-covering}, which we restate for convenience.

\CoveringThree*

Throughout this section, $G=(X,Y,E)$ is a bipartite graph whose bipartition is known to the vertices.
In \Cref{sec:extraction}, we show how to extract a capacity $2$ Hall structure from a set with few neighbors.
In \Cref{sec:search}, we show that such a set can be found close to every vertex, and that sequential extractions combine well.
We then describe the distributed algorithm in \Cref{sec:algorithm} and analyze it in \Cref{sec:analysis}.

\subsection{Extracting capacity-$2$ Hall subgraphs}
\label{sec:extraction}
We first show that a set with fewer than twice as many neighbors as vertices always contains a capacity-$2$ Hall subgraph.

Let $X'$ be such a set, and give each of its vertices capacity two.
The total capacity of $X'$ then exceeds the size of its neighborhood, but this does not guarantee a capacity-2 assignment: a subset $T$ of the neighborhood may have fewer than $|T|/2$ neighbors in $X'$.
The following lemma shows that we can always shrink $X'$ to a nonempty subset $D$ for which no such $T$ exists, so that the entire neighborhood of $D$ can be assigned to $D$.

\begin{restatable}{lemma}{CapacityTwoHallExtraction}
\label{lem:capacity-2-hall-extraction}
Let $R=(X,Y,E_R)$ be a bipartite graph, and let $\varnothing\neq X'\subseteq X$ satisfy $|N_R(X')|<2|X'|$.
Then there exists a set $\varnothing\neq D\subseteq X'$ such that $R[D\cup N_R(D)]$ is a capacity-2 Hall graph with respect to $N_R(D)$.
\end{restatable}

\begin{proof}
We start with $D=X'$ and $S=N_R(X')$, and repeatedly remove obstructions to the capacity-2 Hall condition.
Throughout the procedure, we maintain the invariants
\[
    S=N_R(D)
    \qquad\text{and}\qquad
    |S|<2|D|.
\]
The first invariant ensures that the structure contains every neighbor of its doubled side, and the second that the doubled side remains nonempty.
Both hold initially by assumption.

Consider the current graph $H=R[D\cup S]$.
If it is a capacity-2 Hall graph with respect to $S$, we are done.
Otherwise, there exists a set $T\subseteq S$ with $|T|>2|N_H(T)|$.
Let $U=N_H(T)\subseteq D$.
To remove this obstruction while preserving the first invariant, we delete $U$ from the doubled side and recompute the single side:
\[
    D'=D\setminus U,
    \qquad
    S'=N_R(D').
\]
Since every vertex of $D$ adjacent to $T$ belongs to $U$, no vertex of $D'$ is adjacent to $T$, and hence $S'\subseteq S\setminus T$.
The crucial point is that this deletion preserves the second invariant: it removes at least $|T|$ vertices requiring an assigned edge, but only $2|U|<|T|$ units of capacity.
Formally,
\[
    |S'|\leq|S|-|T|<2|D|-2|U|=2|D'|.
\]
Thus both invariants hold for $D'$ and $S'$, and in particular $D'\neq\varnothing$.

The single side strictly shrinks with every deletion, so the procedure terminates.
At termination, $D\neq\varnothing$ and $R[D\cup N_R(D)]$ satisfies the capacity-2 Hall condition.
The second statement follows from \Cref{lem:cap2hall}.
\end{proof}

By symmetry, \Cref{lem:capacity-2-hall-extraction} also holds with the roles of $X$ and $Y$ exchanged.
We denote by $\extract(R,A)$ the procedure described in \Cref{alg:extract}, which, given a nonempty set $A$ contained in one side of $R$ with $|N_R(A)|<2|A|$, returns a closed Hall structure $(D,S,F)$ in $R$ with $D\subseteq A$.

\begin{algorithm}[htb]
\caption{$\extract(R,A)$}
\label{alg:extract}
\begin{algorithmic}[1]
\Require A bipartite graph $R$, a nonempty set $A$ contained in one side of $R$ with $|N_R(A)|<2|A|$.
\State $D\gets A$, $S\gets N_R(A)$
\While{there is $T\subseteq S$ with $|T|>2|N_R(T)\cap D|$}
    \Comment{choose the lexicographically smallest such $T$}
    \State $D\gets D\setminus N_R(T)$
    \State $S\gets N_R(D)$
\EndWhile
\State $F\gets$ a capacity-2 assignment of $S$ to $D$
    \Comment{exists by \Cref{lem:cap2hall}}
\State \Return $(D,S,F)$
\end{algorithmic}
\end{algorithm}

\subsection{Local search and sequential extractions}
\label{sec:search}

We have found how to extract capacity-$2$ Hall subgraphs using sets which contain fewer than twice as many neighbors as vertices.
We now show that such sets can be found within distance $O(\log n)$ of every vertex in $G$ in \Cref{obs:local-expansion}. 
Then, in \Cref{lem:unionhallgraph} we will show that these capacity-$2$ Hall subgraphs can be combined together and still maintain interesting structural properties.

\Cref{obs:local-expansion} is simply proven thanks to local expansion rule. Take the ball $B_G(r,k)$ that is to say the nodes at distance at most $k$ of a node $r$.
Either $|B_G(r,k)|\geq 2^{k-1}$ or there is $k'$ such that $|B_G(r,k)|<|B_G(r,k'+1)|$. Since $k$ can be at most $\log n + 1$ we get our result. 
\begin{observation}
\label{obs:local-expansion}
Let $R$ be a bipartite graph with at most $n$ vertices and let $r$ be a vertex of $R$.
Let $A_0=\{r\}$ and $A_{i+1}=N_R(A_i)$ for $i\geq 0$.
Then there exists an index $0\leq i\leq 2\log n-1$ such that $|N_R(A_i)|<2|A_i|$ and $|N_R(A_j)|\geq 2|A_j|$ for all $j<i$.
Moreover, $A_i$ is nonempty, contained in one side of $R$, and satisfies
\[
    A_i\subseteq B_R(r,2\log n-1).
\]
\end{observation}

\begin{proof}
Since $R$ is bipartite, each $A_j$ is contained in one side of $R$, with the sides alternating as $j$ increases, and every vertex of $A_j$ is at distance at most $j$ from $r$ in $R$.
If $|N_R(A_j)|\geq 2|A_j|$ held for every $0\leq j<2\log n$, then $|A_{2\log n}|\geq 2^{\log n}|A_0|=2^{\log n}>n$, a contradiction.
Hence the smallest index $i$ with $|N_R(A_i)|<2|A_i|$ satisfies $i\leq \log n$.
By the choice of $i$, we have $|A_i|\geq 2^i\geq 1$, so $A_i$ is nonempty, and $A_i\subseteq B_R(r,i)\subseteq B_R(r,\log n)$.
\end{proof}

Each root extracts several closed Hall structures one after the other, deleting the vertices of each extracted structure before the next extraction.
A later structure may have neighbors that were deleted in earlier extractions, so it is not closed in the original graph.
The next lemma shows that every such neighbor belongs to an \emph{earlier single side}, so that the union of all extracted structures is again closed in the original graph.

\begin{lemma}
\label{lem:unionhallgraph}
Let $G_1=G$, and for $i=1,\ldots,k$, let $(D_i,S_i,F_i)$ be a closed Hall structure in $G_i$ and $G_{i+1}=G_i-(D_i\cup S_i)$.
Let $D=\bigcup_i D_i$, $S=\bigcup_i S_i$, and $F=\bigcup_i F_i$.
Then $D\cap S=\varnothing$, $N_G(D)=S$, and $F$ is a capacity-2 assignment of $S$ to $D$, every edge of which joins $D$ to~$S$.
\end{lemma}

\begin{proof}
Since all vertices of a structure are deleted before the next extraction, the sets $D_i\cup S_i$ are pairwise disjoint.
Moreover, every vertex is incident to edges of at most one assignment $F_i$, and every edge of $F_i$ joins $D_i$ to $S_i$, so $F$ is a capacity-2 assignment of $S$ to $D$.

It remains to show $N_G(D)=S$.
Every $s\in S_i$ has an assigned edge in $F_i$ to a vertex of $D_i$, and hence $S\subseteq N_G(D)$.
For the converse, let $d\in D_i$ and let $u$ be a neighbor of $d$ in $G$.
If $u$ is a vertex of $G_i$, then $u\in N_{G_i}(D_i)=S_i$.
Otherwise, $u$ was deleted in some step $j<i$, that is, $u\in D_j\cup S_j$.
If we had $u\in D_j$, then $d$, which is a vertex of $G_j$, would belong to $N_{G_j}(D_j)=S_j$, and would thus have been deleted in step $j$, contradicting $d\in D_i$.
Hence $u\in S_j$.
In either case $u\in S$, which proves $N_G(D)\subseteq S$.
\end{proof}

\subsection{The algorithm}
\label{sec:algorithm}

Our algorithm, given in \Cref{alg:mainalg}, consists of two phases.
In the first phase, every vertex acts as a root and computes, without further communication after collecting its $2\log n$-hop neighborhood, a triple $(D_r,S_r,F_r)$.
In the second phase, the roots send their assigned edges as proposals, and every vertex selects one proposal based on the root identifiers.

\paragraph{Phase 1: the assignment of a root.}
This phase builds upon what we showed in \Cref{sec:extraction} and \Cref{sec:search}.
Root $r$ first collects the induced subgraph $G[B_G(r,2\log n)]$; all subsequent computations of this phase are performed locally by~$r$.
The root maintains a residual graph $R$, initially equal to $G[B_G(r,2\log n)]$, and repeats the following steps as long as $r$ is a vertex of $R$:
\begin{enumerate}
    \item Starting from $A=\{r\}$, replace $A$ by $N_R(A)$ until $|N_R(A)|<2|A|$.
    \item Compute $(D,S,F)\gets\extract(R,A)$, exchanging the roles of the two sides if $A\subseteq Y$.
    \item Store $(D,S,F)$ and delete $D\cup S$ from $R$.
\end{enumerate}
Let $D_r$, $S_r$, and $F_r$ be the unions of all doubled sides, single sides, and assignments stored by~$r$.
Note that $D_r$ and $S_r$ describe the roles of vertices in this construction, and either may contain vertices of both $X$ and $Y$.

\paragraph{Phase 2: proposals and selection.}
Now comes the second step which is done simultaneously by the nodes in $G$. Let $r$ be our root node. For every $u\in S_r$, the assignment $F_r$ contains exactly one edge incident to $u$, which we denote by $e_r(u)$.
Root $r$ sends the proposal $(\ID(r),e_r(u))$ to every $u\in S_r$.
After all proposals have arrived, every vertex that received at least one proposal selects the edge proposed by the root with the largest identifier, and notifies the other endpoint of this edge.
A vertex that receives no proposal selects no edge.
The output $M$ consists of all selected edges.

\begin{algorithm}[htb]
\caption{Computing a \cthree}
\label{alg:mainalg}
\begin{algorithmic}[1]
\Require A bipartite graph $G$ with known bipartition, unique identifiers, and known $n=|V(G)|$.
\Statex \textit{Phase 1: every root computes its assignment}
\ForAll{vertices $r$ in parallel}
    \State Collect $G[B_G(r,2\log n)]$ and set $R\gets G[B_G(r,2\log n)]$
        \Comment{$O(2\log n)$ rounds}
    \State $D_r,S_r,F_r\gets\varnothing,\varnothing,\varnothing$
    \While{$r\in V(R)$}
        \Comment{local computation}
        \State $A\gets\{r\}$
        \While{$|N_R(A)|\geq 2|A|$}
            \State $A\gets N_R(A)$
        \EndWhile
        \State $(D,S,F)\gets\extract(R,A)$
        \State $D_r\gets D_r\cup D$, $S_r\gets S_r\cup S$, $F_r\gets F_r\cup F$
        \State $R\gets R-(D\cup S)$
    \EndWhile
\EndFor
\Statex \textit{Phase 2: vertices select among proposals}
\ForAll{vertices $r$ in parallel}
    \State Send $(\ID(r),e_r(u))$ to every $u\in S_r$
        \Comment{$O(2\log n)$ rounds}
\EndFor
\ForAll{vertices $u$ in parallel}
    \If{$u$ received a proposal}
        \State Select the edge proposed by the root with the largest identifier
        \State Notify the other endpoint of the selected edge
            \Comment{$1$ round}
    \EndIf
\EndFor
\State \Return $M$, the set of all selected edges
\end{algorithmic}
\end{algorithm}

\subsection{Analysis}
\label{sec:analysis}

We first show that the first phase is well-defined and that every root obtains a triple with the desired properties.
The only subtlety is that the root only knows its radius-$2\log n$ ball, whose boundary vertices may have neighbors outside of it; we show that no such vertex is ever placed in a doubled side.

\begin{lemma}
\label{lem:local-assignment}
For every root $r$, the first phase terminates, and its output satisfies
\begin{equation}
\label{eq:local-assignment}
    D_r\cap S_r=\varnothing,
    \qquad
    r\in D_r\cup S_r,
    \qquad
    N_G(D_r)=S_r,
\end{equation}
and $F_r$ is a capacity-2 assignment of $S_r$ to $D_r$, every edge of which joins $D_r$ to $S_r$.
Moreover, $S_r\subseteq B_G(r,2\log n)$.
\end{lemma}

\begin{proof}
Let $R_1=G[B_G(r,2\log n)]$, and let $R_i$ be the residual graph at the beginning of the $i$-th iteration of the outer loop.
Let $G_1=G$ and $G_i=G-\bigcup_{j<i}(D_j\cup S_j)$, where $(D_j,S_j,F_j)$ is the structure extracted in iteration $j$, so that $R_i=G_i[B_G(r,2\log n)\cap V(G_i)]$.

Consider iteration $i$, so that $r\in V(R_i)$.
By \Cref{obs:local-expansion} applied to $R_i$, which has at most $n$ vertices, the inner loop terminates with a nonempty set $A$ contained in one side of $R_i$, such that $|N_{R_i}(A)|<2|A|$ and $A\subseteq B_{R_i}(r,2\log n-1)\subseteq B_G(r,2\log n-1)$.
By \Cref{lem:capacity-2-hall-extraction}, the call to $\extract$ returns a closed Hall structure $(D_i,S_i,F_i)$ in $R_i$ with $D_i\subseteq A$.
Since $D_i\subseteq B_G(r,2\log n-1)$, every neighbor of $D_i$ in $G$ lies in $B_G(r,2\log n)$, and therefore $N_{G_i}(D_i)=N_{R_i}(D_i)=S_i$.
In other words, $(D_i,S_i,F_i)$ is also a closed Hall structure in $G_i$.

Since every iteration deletes the nonempty set $D_i$, the outer loop terminates, and by its stopping condition, $r$ belongs to some $D_i\cup S_i$, that is, $r\in D_r\cup S_r$.
Applying \Cref{lem:unionhallgraph} to the sequence of extracted structures yields the remaining properties.
Finally, $S_r=N_G(D_r)\subseteq B_G(r,2\log n)$ since $D_r\subseteq B_G(r,2\log n-1)$.
\end{proof}

We now turn to the second phase.
Recall that every root $r$ sends a proposal to each vertex of its single side $S_r$.
Every vertex that receives at least one proposal selects the edge proposed by the root with the largest identifier, and the output $M$ consists of all selected edges.
It remains to show that $M$ satisfies the two conditions of \Cref{def:covering} with $b=3$. The second condition in \Cref{lem:coverage} and the first in \Cref{lem:degree}.

We first prove the second condition of \Cref{def:covering}: every edge has an endpoint that selects an edge or is incident to a selected edge.
Every vertex in a single side selects an edge, so it suffices to consider a vertex $v$ that lies in no single side.
By \Cref{lem:local-assignment}, $v$ belongs to the structure it computes as a root, so $v$ must lie on the doubled side of that structure.
All neighbors of $v$ are then in a single side, and hence each of them selects an edge.

\begin{lemma}
\label{lem:coverage}
For every edge $uv$ of $G$, we have $\deg_M(u)+\deg_M(v)\geq 1$.
\end{lemma}
    
\begin{proof}
We show that every vertex $v$ with $\deg_M(v)=0$ has only neighbors $u$ with $\deg_M(u)\geq 1$, which implies the claim.
If $v\in S_r$ for some root $r$, then $v$ receives a proposal from $r$ and selects an incident edge, so $\deg_M(v)\geq 1$.
Otherwise, since $v\in D_v\cup S_v$ by \Cref{lem:local-assignment}, we have $v\in D_v$, and hence $N_G(v)\subseteq N_G(D_v)=S_v$.
Every neighbor of $v$ thus receives a proposal from root $v$, and selects an incident edge.
\end{proof}

We now prove the first condition of \Cref{def:covering}.
A vertex $v$ selects at most one edge itself, so it suffices to show that its neighbors select at most two edges toward it.
What we show is that all of these edges must come from the same assignment, namely that of the root with the largest identifier among those having $v$ on their doubled side.
Since $v$ has capacity two in this assignment, there are at most two such edges.
Here the equality from \Cref{lem:local-assignment}, $N_G(D_r)=S_r$ is essential. 
Basically for a node $v$ in a set $D_r$, all the neighbors of $v$ in $G$ will be in $S_r$.
\begin{lemma}
\label{lem:degree}
For every vertex $v$ of $G$, we have $\deg_M(v)\leq 3$.
\end{lemma}

\begin{proof}
Vertex $v$ selects at most one edge itself.
We show that all edges selected toward $v$ by its neighbors come from a single assignment $F_{r_*}$, which contributes at most two such edges.

Suppose that a neighbor $u$ of $v$ selects the edge $uv=e_r(u)$ proposed by some root $r$.
Then $u\in S_r$, and since every edge of $F_r$ joins $D_r$ to $S_r$ and $D_r\cap S_r=\varnothing$, we have $v\in D_r$.
In particular, if $v$ belongs to no set $D_r$, no neighbor of $v$ selects an edge toward $v$, and $\deg_M(v)\leq 1$.

Otherwise, let $r_*$ be the root with the largest identifier such that $v\in D_{r_*}$.
By the above, $v\in D_r$, and hence $\ID(r)\leq\ID(r_*)$ by the choice of $r_*$.
On the other hand, $u\in N_G(v)\subseteq N_G(D_{r_*})=S_{r_*}$ by \Cref{lem:local-assignment}, so $u$ also receives a proposal from $r_*$.
Since $u$ selects the proposal with the largest root identifier, $\ID(r)\geq\ID(r_*)$.
As identifiers are unique, $r=r_*$.

Consequently, every edge selected toward $v$ by a neighbor belongs to $F_{r_*}$, and there are at most two such edges since $\deg_{F_{r_*}}(v)\leq 2$.
Including the edge that $v$ may select itself, we obtain $\deg_M(v)\leq 3$.
\end{proof}

We now prove the running time of our algorithm.
\begin{lemma}
\label{lem:rounds}
\Cref{alg:mainalg} runs in $O(\log n)$ rounds.
\end{lemma}

\begin{proof}
Collecting the induced subgraphs $G[B_G(r,2\log n)]$ takes $O(\log n)$ rounds, and all computations of the first phase after that are performed locally.
In the second phase, every proposal is sent from a root $r$ to a vertex of $S_r\subseteq B_G(r,2\log n)$, by \Cref{lem:local-assignment}.
Since messages are of unbounded size, all proposals can be delivered simultaneously in $O(\log n)$ rounds, and the final notifications take one additional round.
\end{proof}

We now prove the main theorem of the section.
\begin{proof}[Proof of \Cref{thm:intro-covering}]
By \Cref{lem:coverage,lem:degree}, the output of \Cref{alg:mainalg} is a \cthree of $G$, and by \Cref{lem:rounds}, it is computed in $O(\log n)$ rounds.
\end{proof}

\section{From covering 3-matchings to approximate matchings}
\label{sec:matching}

We now use \Cref{thm:intro-covering} to prove \Cref{thm:maximum-matching}, which we restate for convenience.

\MaximumMatching*

We first run \Cref{alg:mainalg} on the bipartite double cover of the input graph $G$, which $G$ can simulate by letting every vertex simulate its two copies.
This gives a \cthree of the double cover.
We then keep every edge of $G$ that has at least one selected copy, and call the resulting edge set $F$.
Since every vertex of $G$ has two copies, each incident to at most three selected edges, $F$ has maximum degree at most six.
By the coverage condition, the set $C$ of vertices incident to $F$ is a vertex cover of $G$, and hence $\nu(G)\leq|C|$.
Finally, we compute a maximal matching $Q$ of the graph formed by $F$.
By maximality, every vertex of $C$ is either an endpoint of an edge of $Q$ or adjacent in $F$ to such an endpoint, and every edge of $Q$ accounts for at most $12$ vertices in this way.
Therefore,
\[
    \nu(G)\leq|C|\leq 12|Q|,
\]
that is, $Q$ is a $12$-approximation of a maximum matching.\begin{proof}
Let $G=(V,E)$ be an $n$-vertex graph, and let
\[
    G_b=(V\times\{0\},V\times\{1\},E_b)
\]
be its bipartite double cover, where for every edge $uv\in E$, we create two edges $(u,0)(v,1)$ and $(v,0)(u,1)$.
Each vertex $v$ simulates its two copies, which receive the distinct identifiers $(\ID(v),0)$ and $(\ID(v),1)$ and know their side of the bipartition.
Since a copy of $u$ and a copy of $v$ can only be adjacent in $G_b$ if $uv\in E$, one round on $G_b$ can be simulated in one round on $G$.

We apply \Cref{alg:mainalg} to $G_b$ with size parameter $2n$, and obtain a \cthree $B\subseteq E_b$ in $O(\log n)$ rounds by \Cref{thm:intro-covering}.
Projecting $B$ onto $G$, we obtain the edge set
\[
    F=\{uv\in E : (u,0)(v,1)\in B\text{ or }(v,0)(u,1)\in B\}.
\]
Every edge of $F$ incident to a vertex $v$ is the projection of an edge of $B$ incident to a copy of $v$, and distinct edges of $F$ are projections of distinct edges of $B$.
As both copies of $v$ have degree at most three in $B$, we obtain $\deg_F(v)\leq 6$ for every $v\in V$.

Let $C=\{v\in V:\deg_F(v)>0\}$.
We claim that $C$ is a vertex cover of $G$.
Indeed, if both endpoints of an edge $uv\in E$ were outside $C$, then $(u,0)$ and $(v,1)$ would both be incident to no edge of $B$, contradicting the coverage condition of $B$ for the edge $(u,0)(v,1)$ of $G_b$.
Since every matching of $G$ has at most one edge incident to each vertex of the vertex cover $C$, we have $\nu(G)\leq|C|$.

Next, we compute a maximal matching $Q$ of the graph $(V,F)$, which has maximum degree at most six, in $O(\log^* n)$ rounds by \Cref{lem:bounded-degree-mm}.
By maximality of $Q$, every vertex of $C$ is either an endpoint of an edge of $Q$ or adjacent in $F$ to such an endpoint.
Writing $N_F[x]$ for the closed neighborhood of $x$ in $(V,F)$, we obtain
\[
    C\subseteq\bigcup_{xy\in Q}\bigl(N_F[x]\cup N_F[y]\bigr).
\]
For every $xy\in Q$, both closed neighborhoods contain both $x$ and $y$, and hence
\[
    |N_F[x]\cup N_F[y]|\leq\deg_F(x)+\deg_F(y)\leq 12.
\]
Consequently, $\nu(G)\leq|C|\leq 12|Q|$, that is, $Q$ is a $12$-approximation of a maximum matching.
The total round complexity is $O(\log n)+O(\log^* n)=O(\log n)$.
\end{proof}

\section*{Acknowledgements}
\Cref{thm:intro-covering} (the entire \Cref{sec:covering} and \Cref{sec:matching}) was obtained by the authors without the use of AI.
For the write-up, GPT-6.1 and Claude Opus 5.5 have been used for literature review and language editing and have assisted in drafting versions of technical and related-work sections. 
All generated content has been carefully checked and modified by the authors. The authors assume responsibility for all content.

Funded by the European Union. Views and opinions expressed are however those of the author(s) only and do not necessarily reflect those of the European Union or the European Research Council. Neither the European Union nor the granting authority can be held responsible for them. This work is supported by ERC grant \href{https://doi.org/10.3030/101162747}{OLA-TOPSENS} (grant agreement number 101162747) under the Horizon Europe funding programme.

\bibliographystyle{alpha}
\bibliography{references}

\end{document}